\documentclass[aps,prl,preprint,superscriptaddress]{revtex4-2}

\usepackage{graphicx}
\usepackage{dcolumn}
\usepackage{bm}
\usepackage{amsmath}
\usepackage{lineno}
\usepackage{amsmath}
 \usepackage{xcolor}
 \usepackage{braket}
\usepackage{float}

\begin{document}


\title{Large Scale Quantum Time Photonic Ising Machine}

\author{Mario Zitelli}
\affiliation{Department of Physics, Università degli Studi di Roma Sapienza, Piazzale A. Moro 5, 00185 Rome, Italy}
\email{mario.zitelli@uniroma1.it}

\author{Marcello Calvanese Strinati}
\affiliation{Enrico Fermi Research Center (CREF), 00184 Rome, Italy}

\author{Claudio Conti}
\affiliation{Department of Physics, Università degli Studi di Roma Sapienza, Piazzale A. Moro 5, 00185 Rome, Italy}




\date{\today}

\begin{abstract}
 We propose a quantum photonic Ising machine for the analog computation of the Ising Hamiltonian via photon counting. In this approach, temporal bins are amplitude-modulated to encode both coupling coefficients and spins. Operating in the classical regime, the Ising Hamiltonian is evaluated from the optical spectrum; in the quantum regime, output photon counts yield the Hamiltonian by exploiting quantum parallelism. The efficiency with which this photonic architecture addresses optimization problems establishes it as a high-speed, room-temperature quantum computer capable of scaling to a large number of qubits.
\end{abstract}


\maketitle

\section{Introduction}
\maketitle

Optical neural networks (ONNs) have attracted renewed interest, driven by advances in photonic integration, nonlinear optics, and advanced materials. The demand for low-dissipation neuromorphic computing has focused attention on optical technologies, which can perform massive numbers of multiply–accumulate (MAC) operations through simple transformations and interactions of electromagnetic fields. Several ONN architectures have been proposed in the literature \cite{Sunny_10.1145/3459009,Shastri_NatPhot2021}.

Photonic Ising machines (PIMs) are ONNs that map Ising models onto the optical domain by encoding spins in binary-valued parameters of propagating light, such as amplitude, phase, or polarization. The output optical intensity measured by a detector generally provides access to the absolute value of the Ising Hamiltonian.
An early theoretical model of a photonic Ising machine was proposed in \cite{Utsunomiya:11}, based on master–slave laser coupling.
A coherent Ising machine (CIM) was experimentally demonstrated in \cite{Marandi2014} using a free-space bow-tie optical cavity incorporating a periodically poled lithium niobate (PPLN) waveguide as a phase-sensitive amplifier acting on a train of pulses that encode spin variables.
A CIM network was experimentally implemented in \cite{Inagaki:nphoton.2016.68} using two pulsed pumps coupled to a fiber loop containing a highly nonlinear fiber, a bandpass filter, a polarization controller, and an MZI with a one-pulse delay. Signal and idler pulses with phases locked to $0$ or $\pi$ were generated in the loop through dual-pump four-wave mixing (FWM). Two consecutive pulses interfered constructively or destructively in the MZI, thereby implementing a one-dimensional Ising Hamiltonian. The individual pulses corresponded to time-multiplexed DOPOs, with a total of 10,000 OPOs multiplexed in the system. CIMs based on fiber OPOs were also experimentally demonstrated in \cite{Honjo:doi:10.1126/sciadv.abh0952}. The fiber loop comprised a nonlinear PPLN waveguide, 5 km of polarization-maintaining fiber, a phase controller, and a bandpass filter.

While the CIM relies on temporal modulation of optical pulses, an experimental demonstration of a spatial PIM (SPIM) was reported in \cite{Pierangeli:PhysRevLett.122.213902}. An amplitude-modulated beam was encoded with spins by using an SLM to impose binary phase shifts on the beam pixels. A camera placed in the Fourier plane of the SLM directly measured a Mattis Hamiltonian of the form $H=-\sum_{jk}J_{jk}\sigma_j\sigma_k$,
where $J_{jk}\propto \xi_j\xi_k I_T(2W(j-k))$. Here, $\xi_j$ denotes the quenched variables imposed by amplitude modulation, $\sigma_j$ represents the spins encoded by the SLM, $2W$ is the pixel size, and $I_T$ is the Fourier transform of the target image. The system was experimentally demonstrated for spin configurations containing up to $N=274\times274$ spins. The SPIM was subsequently improved by introducing two SLMs and an output camera positioned in the Fourier plane \cite{pierangeli2020} enabling adiabatic optimization.
A SPIM based on wavelength-division multiplexing (WDM) was experimentally demonstrated in \cite{Luo:doi:10.1126/sciadv.adg6238}. A supercontinuum laser and a diffraction grating generated $N_x$ wavelengths that illuminated the columns of an SLM. The $j$-th row of the SLM encoded, through phase modulation, a gauge-transformed spin configuration $\sigma_j^{\prime k}=\xi_j^k\sigma_j$,
which incorporated both the spin configuration and the interaction strengths. Consequently, $N_x$ Mattis Hamiltonians could be measured simultaneously as an incoherent sum of the different wavelength channels using a camera placed in the Fourier plane of the SLM.
A modified SPIM architecture employing three SLMs was subsequently proposed in \cite{Ouyang_2024}. In this architecture, the summation in the Fourier plane was avoided by propagating the spins as independent Gaussian beams. Vector–matrix multiplication was performed by combining the individual beams separately.
In \cite{Veraldi:PhysRevLett.134.063802}, a 32-spin SPIM was experimentally demonstrated using a single SLM and a focal-plane-division method. The Ising Hamiltonian was expressed as a linear combination of Mattis Hamiltonians:

\begin{equation}
H(\sigma)=\sum_{l=1}^K \lambda_l H_l(\sigma)=-\sum_{l=1}^K\sum_{i \ne j=1}^N \lambda_l\xi_i^{(l)}\xi_j^{(l)}\sigma_i\sigma_j   ,
\label{eq:MattisH}
\end{equation}

with each Hamiltonian associated with an SLM row and the spins replicated across the columns. The individual Hamiltonians were measured using a camera positioned in the Fourier plane. More recently, a SPIM was implemented by modulating an optical beam using a phase-only SLM \cite{Feng:10.1117/1.AP.7.4.046001},
depending on the number of allowed phase values, the system implemented either an $XY$ or an Ising model.
In \cite{Yang:hc5s-pwcd} the focal-plane-division method was extended to the spatial multiplexing of $5 \times 5$ Dammann gratings, and time multiplexing of different Mattis models, achieving 10-channel multiplexing.

Quantum optical neural networks deserve particular attention because they extend neural-network concepts to the quantum-optical domain. Their applications range from reproducing conventional neural-network functions at the quantum level to implementing quantum operations and gate networks that cannot be realized by classical systems. Progress toward quantum ONNs has encompassed both the verification of fundamental quantum properties and the development of complex quantum reservoir computing architectures.
The QONN architecture was first theoretically proposed and numerically investigated in \cite{Steinbrecher2019}. Fock states $\ket{i_j}$, representing $i$ photons in the $j$-th optical mode, were injected into a network comprising $K$ layers. Each layer consisted of a linear unitary transformation $U_k$, which applied phase shifts, followed by a nonlinear layer $\Sigma$, implementing single-mode Kerr interactions. The overall transformation was therefore described by $S=\prod_k\Sigma U_k$. The output was measured using photon counters, and a cost function and an associated Ising Hamiltonian were evaluated. This architecture could be used for quantum information-processing functions, including quantum autoencoders and quantum repeaters.
In \cite{Nokkala2021}, reservoir computing (RC) in the quantum regime was theoretically investigated. The input was encoded into single-mode Gaussian states, which were sequentially injected into a reservoir network of quantum harmonic oscillators. Input states were introduced into the first node by sequentially resetting the state of an ancillary oscillator. The remaining reservoir network generated reservoir states $x_k^R$, which were mapped to real-valued outputs through a trained function $h(x_k^R)$.
A quantum RC architecture was theoretically investigated in \cite{Garcia:PhysRevApplied.20.014051}. The system comprised $M$ copies of pulsed Gaussian squeezed states containing $N$ modes. The $j$-th train of $M$ pulses propagated through a beam splitter (BS), a second-order nonlinear material, and a fiber loop that returned the pulses to the BS, where they overlapped with the subsequent $(j+1)$-th train. A second nonlinear material at the output generated a reservoir comprising $N$ nodes, which were measured using homodyne detection.

CIMs have also been investigated as quantum networks. In \cite{Crisafulli:13}, a system comprising two OPOs in a feedback loop was used to generate controllable squeezed states by varying the phase of the pump beam.
A quantum coherent Ising machine based on OPOs was theoretically proposed in \cite{Tosca:fk9d-k8dc}. The system comprised a bow-tie optical cavity containing a second-order nonlinear material, such as a PPLN waveguide, and an SLM. A pump photon generated signal and idler photons through degenerate parametric down-conversion. Pump depletion introduced an effective two-photon loss mechanism, whereas cavity losses produced one-photon loss. Dissipative coupling between the optical modes was implemented using the SLM, and the quantum spins were encoded in the signs of the oscillating optical fields.
The ability of coupled OPOs to generate controllable via reservoir engineering was theoretically investigated in \cite{Strinati_2025}.

A quantum spatial neural network was experimentally implemented in \cite{Goel2024} using two SLMs placed at the input and output of a multimode fiber (MMF). The SLMs modulated the phases of individual beam pixels, implementing diagonal matrices $P_j=\exp(i\theta_j)$, whereas the MMF mixed the spatial modes through a unitary linear transformation $U_j$. One of two spatially entangled photons was propagated through the network, which was programmed to implement quantum gates, including the Pauli-$X$ and Pauli-$Z$ gates and the Fourier transform.
Recently, quantum Hopfield models and their simulation using multiphoton interference have been demonstrated \cite{Zanfardino:945c-11wt,Xie:PhysRevA.110.032418}.

Among the aforementioned ONN technologies, SPIMs arguably provide one of the most straightforward approaches to implementing massive numbers of MAC operations. Weighted sums involving thousands of variables can be computed simply by focusing an SLM-modulated optical beam with a lens.
Extending these idea to the quantum regime opens the road to a new generation of quantum computers. However, while the classical setup for the SPIM readily applies to the quantum domain to implement many different modern computational paradigms, the way to realize an arbitrary quantum Hamiltonian with single photon counting scaling at a very large number of qubits is still an open issue. A quantum SPIM adopting single photon counting may furnish a valid alternative to other technologies for quantum annealers.~\cite{Hamerly2019}
%

In this work, we propose a classical time photonic Ising machine (TiPIM) based on time bins and a quantum photonic Ising machine (QPIM) that shows how to compute the Ising Hamiltonian by photon counts. We illustrate our idea by a design that exploits a temporal formulation based on time bins. In the classical implementation, SLM pixels are replaced by optical pulses or amplitude levels modulated using high-speed Mach–Zehnder modulators. In the quantum implementation, the Ising Hamiltonian is evaluated directly by measuring the output photon counts associated with the time bin states. The direct correspondence between time bin photon-count measurements and the quantum Ising Hamiltonian provides a potential route toward high-speed, room-temperature quantum information processing with a scalable number of qubits. We illustrate the theoretical framework underlying the measurement of the Ising Hamiltonian in both classical and quantum regimes. We then describe the quantum architecture in comparison with the classical one in detail. Numerical simulations convergence toward a known ground state and provide insights the performances.

\section{Theory}

In time bin modulated systems \cite{Islam_2019}, a train of $d$ pulses (frame) is amplitude or phase modulated to encode information. Amplitude modulation may consist of weighting the $d$ pulses or zeroing all pulses except the $j$-th time bin in the frame; in the latter case the pulse carries information by pulse-position modulation (PPM). Phase modulation is generally imposed as a differential phase between consecutive pulses of the frame. 

\subsection{Classical TiPIM}

\begin{figure}[H]
\centering
\includegraphics[width=0.8\textwidth]{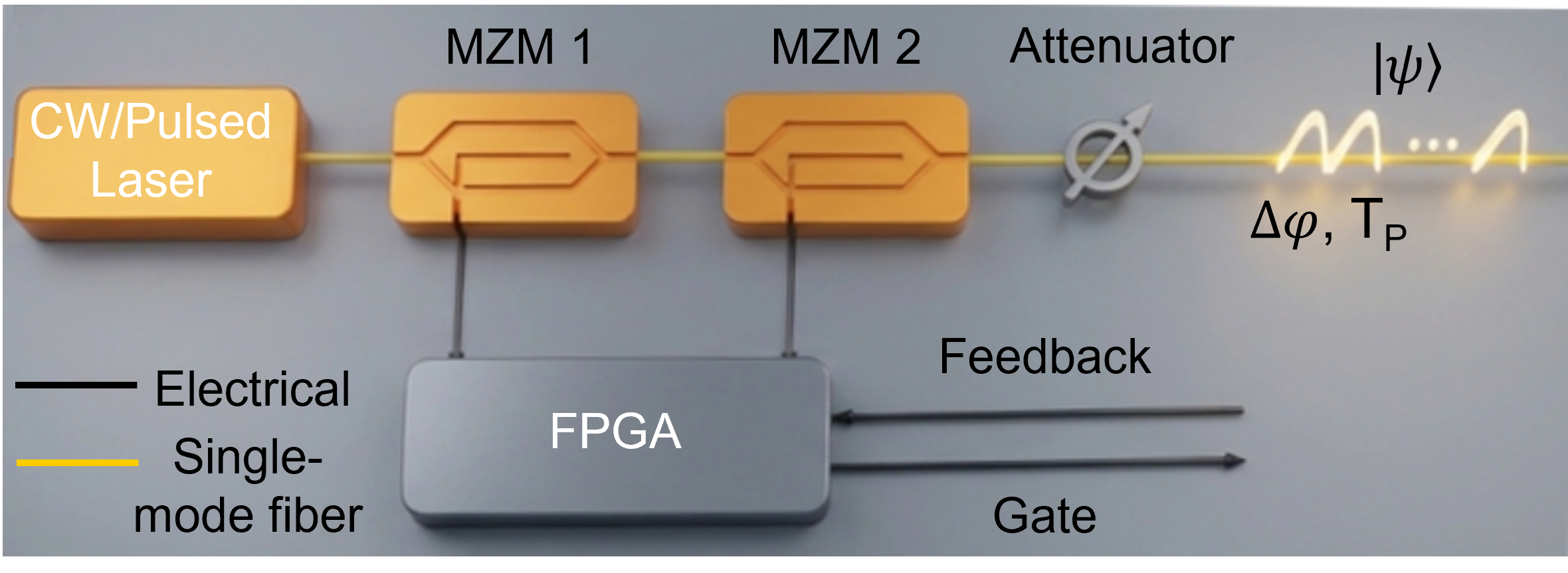}
\caption{Classical photonic Ising machine in the time domain. 
\label{figSource_Classic}}
\end{figure}

We start describing the operation of the PIM in the classical regime, with reference to the temporal domain.
We consider a frame of $d$ time bins obtained by pulses or continuous-wave (CW) radiation with applied signed amplitude modulation.
Figure~\ref{figSource_Classic} shows an example using two cascaded Mach Zehnder push-pull modulators (MZM).
The pulse train $E(t)=\sum_{j=1}^dA(t-t_j)$, with $A(t)$ the pulse complex amplitude, feeds the MZMs whose amplitude transmittance \cite{Li:1230181}
\begin{equation}
T_A(t)=\cos\big[\frac{\pi V(t)}{2V_\pi}\big]    
\label{eq:Tmod}
\end{equation}
is positive or negative; $V(t)$ is the voltage applied by the FPGA, and $V_\pi$ the half-wave voltage.

\begin{figure}[H]
\centering
\includegraphics[width=0.9\textwidth]{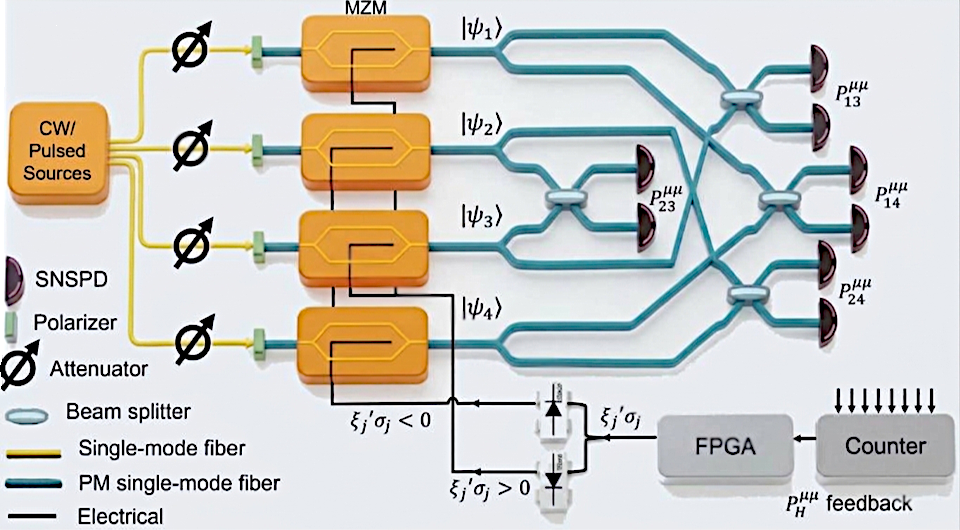}
\caption{Setup of a quantum photonic Ising machine in the time domain.
\label{figSource_Quantum}}
\end{figure}
\unskip

\unskip
A classical TiPIM modulates pulses with an amplitude $\xi_j=\xi(t_j)\in[-b, b]$ as coupling coefficients randomly chosen at the first optimization step, and with spins $\sigma_j=\sigma(t_j)=\pm1$ randomly chosen at the first step and flipped one-by-one at each consecutive optimization step.
With two MZMs, the voltages $V_{1j}=V_1(t_j), V_{2j}=V_2(t_j)$ are chosen during time bin $j$ to obtain cascaded transmission $T_{A1}(t_j)=\xi_j$ and $T_{A2}(t_j)=\sigma_j$. If a single MZM is used instead of two, a voltage $V_j=V(t_j)$ is applied to obtain the desired $T_A(t_j)=\xi_j\sigma_j$, which can be positive or negative. At the MZMs output we have
\begin{equation}
\Psi(t)=\sum_{j=1}^d\xi_j\sigma_jA(t-t_j)  	.
\label{eq:ModulatedA}
\end{equation}
The amplitude and power frequency spectra $I(\omega)=|\tilde{\Psi}(\omega)|^2$ are given by
\begin{equation}
\tilde{\Psi}(\omega)=\sum_{j=1}^d\xi_j\sigma_j\tilde{A}(\omega)e^{-\imath \omega t_j}  	,
\label{eq:AmpSpectrum}
\end{equation}
\begin{equation}
I(\omega)=\sum_{j=1}^d\sum_{k=1}^d\xi_j\xi_k\sigma_j\sigma_k \lvert \tilde{A}(\omega) \rvert^2  e^{-\imath \omega (t_j-t_k)}  	.
\label{eq:PowerSpectrum}
\end{equation}
Spectrum at carrier frequency is the generalized Mattis Hamiltonian, times the spectral peak of the unmodulated pulse
\begin{equation}
I(0)=\sum_{j=1}^d\sum_{k=1}^d\xi_j\xi_k\sigma_j\sigma_k \lvert \tilde{A}(0) \rvert^2=-H  \lvert \tilde{A}(0) \rvert^2		.
\label{eq:ClassicH}
\end{equation}

At each optimization step, the $d-$pulse frame is re-modulated with a flipped spin $\sigma_j$, after receiving the feedback provided by the power spectrum at carrier frequency $I(0)$ of the previous frame.

\subsection{Quantum TiPIM}

The design of the classical transmitter in Fig.~\ref{figSource_Classic} is adapted for use in the quantum regime after attenuating the time bins to quantum power. In the QPIM, the classical transmitter of Fig.~\ref{figSource_Classic}, with two or with a single MZM, modulates a $d-$pulse frame with amplitude
\begin{equation}
\xi'_j\sigma_j=\text{sign}(\xi_j)\sqrt{\lvert \xi_j \rvert}\sigma_j	.
\label{eq:QuantumAmplitude}
\end{equation}
An optical attenuator reduces power to the level of $\mu$ photons per frame of $d$ pulses (or CW time bins), and generally with $\mu\leq 1$. The quantum state at the MZM output is
\begin{equation}
\ket{\psi}=\frac{1}{\sqrt{d}}\sum_{j=1}^d\xi'_j\sigma_j\ket{t_j} 	,
\label{eq:QuantumState1}
\end{equation}
with $\ket{t_j} $ the state of one photon arriving in time bin $t_j$. Two identical transmitters generate twin sequences $\ket{\psi_a}$ and $\ket{\psi_b}$, which enter a 50:50 beam splitter (BS); at the BS input, the joint quantum state is
\begin{equation}
\ket{\psi_a}\ket{\psi_b}=\frac{1}{d}\sum_{j=1}^d\sum_{k=1}^d\xi'_j\xi'_k\sigma_j\sigma_k a_j^\dagger b_k^\dagger e^{i \phi}\ket{\text{vac}}      ,
\label{eq:InJointState1}
\end{equation}
with $a_j^\dagger, b_k^\dagger$ the creation operators at the BS input, $\ket{\text{vac}}$ the vacuum joint state and $\phi$ a phase mismatch between the two inputs, which will be discarded in the following because it does not affect the single and coincidence probabilities. The BS outputs $c_j^\dagger, d_k^\dagger$ have joint state \cite{Islam_2019}
\begin{multline}
  \ket{\psi_c}\ket{\psi_d}=\frac{1}{2d} \sum_{j,k=1}^d \xi'_j\sigma_j (c_j^\dagger+id_j^\dagger)\xi'_k\sigma_k (ic_k^\dagger+d_k^\dagger) \ket{\text{vac}}\\
  = \frac{1}{2d} \Big[ \sum_{j,k} \xi'_j\xi'_k\sigma_j\sigma_k i(c_j^\dagger c_k^\dagger+d_j^\dagger d_k^\dagger) \\ +
\sum_{j,k} \xi'_j\xi'_k\sigma_j\sigma_k (c_j^\dagger d_k^\dagger-d_j^\dagger c_k^\dagger) \Big] \ket{\text{vac}}    .
\label{eq:OutJointState1}
\end{multline}
Coincidences at the BS output are related to the last term of Eq.~\eqref{eq:OutJointState1}; once reordered, the term provides zero probability of coincidences for indistinguishable input states.
Total single counts for detectors at output $c_jc_k$ and $d_jd_k$ have probability
\begin{equation}
P_{jk}^{s}=2 \times \lvert \frac{1}{2d} \xi'_j\xi'_k\sigma_j\sigma_k \rvert^2=\frac{1}{2d^2} \lvert \xi_j\xi_k\sigma_j\sigma_k \rvert
\label{eq:CoincProb1}
\end{equation}
The total probability is the sum of the absolute values given by Eq.\eqref{eq:CoincProb1}, where the sign information, necessary to obtain a Mattis Hamiltonian, is removed; hence, the photon counts deriving from Eq.\eqref{eq:CoincProb1} cannot provide a useful information.
To overcome this problem, we introduce the setup of Fig.~\ref{figSource_Quantum}. Four transmitters are used (each including one or two MZMs), whose modulation signal $\xi'_j\sigma_j$ is split into 2 driving signals composed by only positive (negative) values $\xi'_j\sigma_j$; in time bins with negative (positive) values the optical field is zeroed, hence, those time bins do not cause coincidences nor singles. In transmitters with two MZMs, the sign of $\sigma_j$ must be compared to $\xi'_j$, and it is forced $\sigma_j=0$ in correspondence of those time bins to be zeroed.
The 4 generated time bin states are
\begin{equation}
\begin{split}
\ket{\psi_1}= & \ket{\psi_{j+}}=\frac{1}{\sqrt{d}} \sum_{\xi'_j\sigma_j>0} \xi'_j\sigma_j \ket{t_j} \\
\ket{\psi_2}= & \ket{\psi_{j-}}=\frac{1}{\sqrt{d}} \sum_{\xi'_j\sigma_j<0} \xi'_j\sigma_j \ket{t_j} \\
\ket{\psi_3}= & \ket{\psi_{k+}}=\frac{1}{\sqrt{d}} \sum_{\xi'_k\sigma_k>0} \xi'_k\sigma_k\ket{t_k} \\
\ket{\psi_4}= & \ket{\psi_{k-}}=\frac{1}{\sqrt{d}} \sum_{\xi'_k\sigma_k<0} \xi'_k\sigma_k \ket{t_k} 	.
\label{eq:InStates2}
\end{split}
\end{equation}
States $\ket{\psi_3}, \ket{\psi_4}$ are twin frames to $\ket{\psi_1}, \ket{\psi_2}$, respectively, generated by transmitters with driving signal correlated to the first 2 states in order to measure synchronous singles. The 4 frames are attenuated to the power of $\mu$ photons/frame after a linear polarizer and 1:2 splitter; polarization maintaining fibers are used at the input and output of 4 BS in order to maintain the polarization of the the 4 states. Singles are counted at the output of the 4 BS using single-photon detectors (SNSPD) and photon counting techniques.

From Eq.~\eqref{eq:CoincProb1}, the single probabilities are
\begin{equation}
\begin{split}
  P_{13}^{s}= & \frac{1}{2d^2} \sum_{\xi'_j\sigma_j>0, \xi'_k\sigma_k>0} \lvert \xi_j\xi_k\sigma_j\sigma_k \rvert\\
  =&\frac{1}{2d^2} \sum_{\xi_j\sigma_j>0, \xi_k\sigma_k>0} \xi_j\xi_k\sigma_j\sigma_k \\
P_{14}^{s}= & -\frac{1}{2d^2} \sum_{\xi_j\sigma_j>0, \xi_k\sigma_k<0} \xi_j\xi_k\sigma_j\sigma_k \\
P_{23}^{s}= & -\frac{1}{2d^2} \sum_{\xi_j\sigma_j<0, \xi_k\sigma_k>0} \xi_j\xi_k\sigma_j\sigma_k \\
P_{24}^{s}= & \frac{1}{2d^2} \sum_{\xi_j\sigma_j<0, \xi_k\sigma_k<0} \xi_j\xi_k\sigma_j\sigma_k  	.
\label{eq:CoincProb2}
\end{split}
\end{equation}
Eqs.~\eqref{eq:CoincProb2}, give the quantum generalized Mattis Hamiltonian by measuring the frame singles from the BS outputs
\begin{equation}
P_{H}^{s}=2d^2 (P_{13}^{s}-P_{14}^{s}-P_{23}^{s}+P_{24}^{s})=\sum_{j,k}\xi_j\xi_k\sigma_j\sigma_k = -H	.
\label{eq:QuantumH}
\end{equation}
The setup in Fig.~\ref{figSource_Quantum} uses CW or pulsed sources, adjusted to a linear polarization and propagated to 4 MZMs; drivers are composed only by positive or negative voltages corresponding to samples $\xi'_j \sigma_j$; four beam splitter are used for the combined singles of Eq.~\eqref{eq:CoincProb2}. All the optical signals are passed through polarization maintaining fibers.

In the simplest case, Fock state sources can be used to provide single-photon frame states to the modulators. Alternatively, tuned lasers and attenuators can be adopted to generate weak coherent states; in this case, phase decoherence is maintained among the input time bin frames by employing phase randomization \cite{Islam_2019,Cao_2015}; a decoy state method or the use of SNSPDs with photon-number-resolved detection capability must be used, in order to count only those states associated to single-photon frames.

This setup combines projective measurements on the quantum state to return the value of the classical Ising Hamiltonian
after $N_f$ frame repetitions, suitable for adding a sufficient number of counts. The power from the attenuators can be adjusted to obtain one average count per frames repetition. This corresponds to the choice of amplitudes $\xi_j\in[-\mu/(\sqrt{2}d),\mu/(\sqrt{2}d)]$ for all the Mattis Hamiltonians composing the optimization problem.

The setup can be simplified, at the expense of $4\times$ reduction in calculation speed, using 2 MZM and a single BS. The 4 frames in Eq.~\eqref{eq:InStates2} are alternatively transmitted by the 2 MZMs, and singles from Eq.~\eqref{eq:CoincProb2} are measured sequentially.

\section{Numerical Simulations}

\subsection{Numerical Models}
\label{subsec:Models}

The classical transmitter of Fig.~\ref{figSource_Classic} was numerically simulated in CW regime, using 16 time samples per time bin; the complex amplitude from a CW laser was modeled as $A(t)=\sqrt{P}\exp[i\int \omega_0(t')dt']$, with $P$ the laser power and $\omega_0(t)$ a white Gaussian noise with zero average and the laser linewidth as standard deviation. For the MZM, it was used the model of Eq.~\eqref{eq:Tmod}. 

In order to test the classical performance, a Mattis spin glass problem with random binary distribution $\xi_j=\xi(t_j)=\pm1$ was chosen at the first optimization step, and with spins $\sigma_j=\sigma(t_j)=\pm1$ randomly chosen at the first step and flipped one-by-one at each consecutive optimization step. The frame output spectrum was obtained from Eq.~\eqref{eq:ClassicH} and the negative value was used as the Mattis Hamiltonian $H$.
The used optimization algorithm was the standard simulated annealing (SA) \cite{doi:10.1126/science.220.4598.671}, implemented as the repetition of Metropolis algorithm runs \cite{10.1063/1.1699114}. A suitable tuning of the Gibbs-Boltzmann temperature $T_B$ was imposed during the optimization runs.

To simulate the quantum system of Fig. \ref{figSource_Quantum}, it was necessary to account for state correlation between interacting frames.
The Quantum TiPIM transmitter was simulated generating two time bin sequences $\{A(i)\}, \{B(j)\}, i,j=1,2,..,d$ with $d$ time bins populated from a Gaussian joint probability with jitter $\sigma_t=1$ time bin and probability $(1-\epsilon)=0.95$ of correlated events in corresponding time bins
\begin{equation}
P(i,j)=(1-\epsilon)\exp\Big[-\frac{(i-j)^2}{2\sigma_t^2}\Big]+\frac{\epsilon}{d^2}	.
\label{eq:JointProb}
\end{equation}
$P(i,j)$ is normalized and a cumulative sum is calculated as $cdf=cumsum(P(:))$. A random distribution is discretized between $0$ and $cdf$ to obtain the random population of single time bins $A(i)$ and $B(j)$. The operation is repeated $N$ times to obtain frames $\{A(i)\}, \{B(j)\}$ with nearly uniform population distributed on all time bins. After division by $N$, $\{A(i)\}$ and $\{B(j)\}$ carry one average photon per time bin (which will be further reduced after multiplication by $\xi_j/\sqrt{d}$) and are affected by time jitter, noise and a fraction $\epsilon$ of uncorrelated events.

The initial $\xi_j\in[-b, b]$ and spins $\sigma_j=\sigma(t_j)=\pm1$  were randomly chosen at the first optimization step. The 4 output states were calculated as
\begin{equation}
\begin{split}
\ket{\psi_1}= & \ket{\psi_{j+}}=\frac{1}{\sqrt{d}} \sum_{\xi'_j\sigma_j>0} A(j)\xi'_j\sigma_j \ket{t_j} \\
\ket{\psi_2}= & \ket{\psi_{j-}}=\frac{1}{\sqrt{d}} \sum_{\xi'_j\sigma_j<0} A(j)\xi'_j\sigma_j \ket{t_j} \\
\ket{\psi_3}= & \ket{\psi_{k+}}=\frac{1}{\sqrt{d}} \sum_{\xi'_j\sigma_j>0} B(j)\xi'_j\sigma_j\ket{t_j} \\
\ket{\psi_4}= & \ket{\psi_{k-}}=\frac{1}{\sqrt{d}} \sum_{\xi'_j\sigma_j<0} B(j)\xi'_j\sigma_j \ket{t_j} 	.
\label{eq:InStates3}
\end{split}
\end{equation}
Equations~\eqref{eq:CoincProb2} and \eqref{eq:QuantumH} provide the singles array $P_H^{s}(i,j)$, and the output Mattis Hamiltonian $H=-\sum_{i,j} P_H^{s}(i,j)$. The normalization $b$ for the amplitudes $\frac{1}{\sqrt{d}} A(j)\xi_j$ and $\frac{1}{\sqrt{d}} B(j)\xi_j$ was chosen to obtain 1 average count per transmitted 4-frame set, this corresponded to $b=1/(\sqrt{2}d)$.
Frames were re-transmitted $N_f$ times to cumulate counts corresponding to one optimization step.

\subsection{Classical TiPIM Numerical Simulations}

To validate and estimate the performance of the classical TiPIM, we simulated the transmitter of Fig.~\ref{figSource_Classic} in CW regime to solve a Mattis spin glass problem using a standard simulated annealing algorithm (SA), as described in section Numerical Models.

A test with $d=256$ spins and baud rate (time bin rate) $R=10$ Gbaud/s was performed; a CW laser with 10 MHz linewidth was chosen. Figs. \ref{figSKclassic_InFrame} and \ref{figSKclassic_InSpectrum} in the Supplementary Information show the initial frame and power spectrum centered at the carrier frequency; $H$ equals the spectrum at 0 THz (in linear scale and with opposite sign).

The SA algorithm provided Hamiltonian convergence after 40000-60000 runs, as it is illustrated in Fig. \ref{figSKclassic_OutH}; the corresponding final frame and spectrum are shown in supplementary Figs. \ref{figSKclassic_OutFrame} and \ref{figSKclassic_OutSpectrum}, respectively. As expected, the final frame was composed only by positive $\xi_j\sigma_j$ values; the final spectrum closely reproduced the simulated laser linewidth.

At the tested speed, 256-spin optimized Hamiltonians could be obtained at the rate of approx. 2 kHz.

\begin{figure}[H]
\centering
\includegraphics[width=0.6\textwidth]{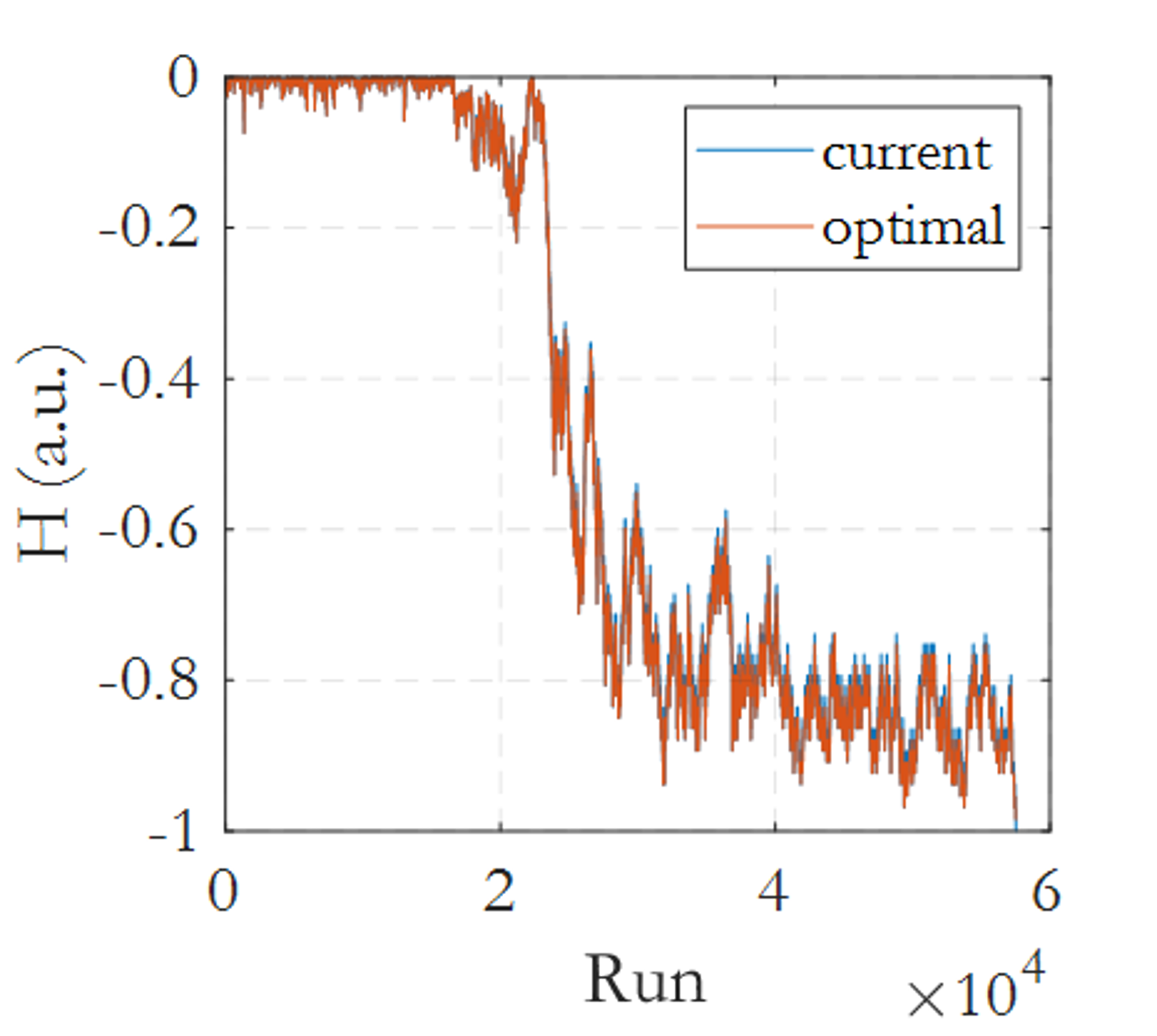}
\caption{Hamiltonian evolution in the classical Mattis test.\label{figSKclassic_OutH}}
\end{figure}

\subsection{Quantum TiPIM Numerical Simulations}

A different approach was used to simulate the system of Fig. \ref{figSource_Quantum}, accounting for state correlation between interacting frames, as described in section Numerical Models. 

Frames were re-transmitted $N_f$ times to cumulate counts corresponding to one optimization step.
Equations~\eqref{eq:CoincProb2} and \eqref{eq:QuantumH} provided the singles array $P_H^{s}(i,j)$, and the output Mattis Hamiltonian $H=-\sum_{i,j} P_H^{s}(i,j)$.

In order to test the quantum performance, a Mattis spin glass problem with $d=256$ spins was used. A random binary distribution $\xi_j=\pm b$ was chosen at the first optimization step, and spins $\sigma_j=\pm1$ were randomly chosen at the first step and flipped one-by-one at each consecutive optimization step. As in the classical case, the optimization algorithm is the standard simulated annealing (SA), implemented as the repetition of Metropolis algorithm runs. A suitable tuning of the Gibbs-Boltzmann temperature $T_B$ was imposed during the optimization runs.

\begin{figure}[H]
\centering
\includegraphics[width=0.8\textwidth]{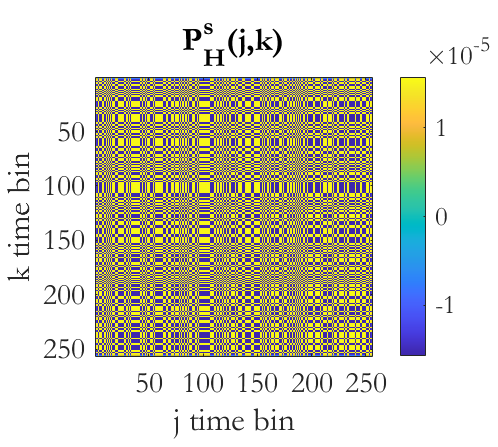}
\caption{Input counts array of a quantum Mattis test with $d=256$ time bins.\label{figSKquantum_InPhArray}}
\end{figure}

\begin{figure}[H]
\centering
\includegraphics[width=0.8\textwidth]{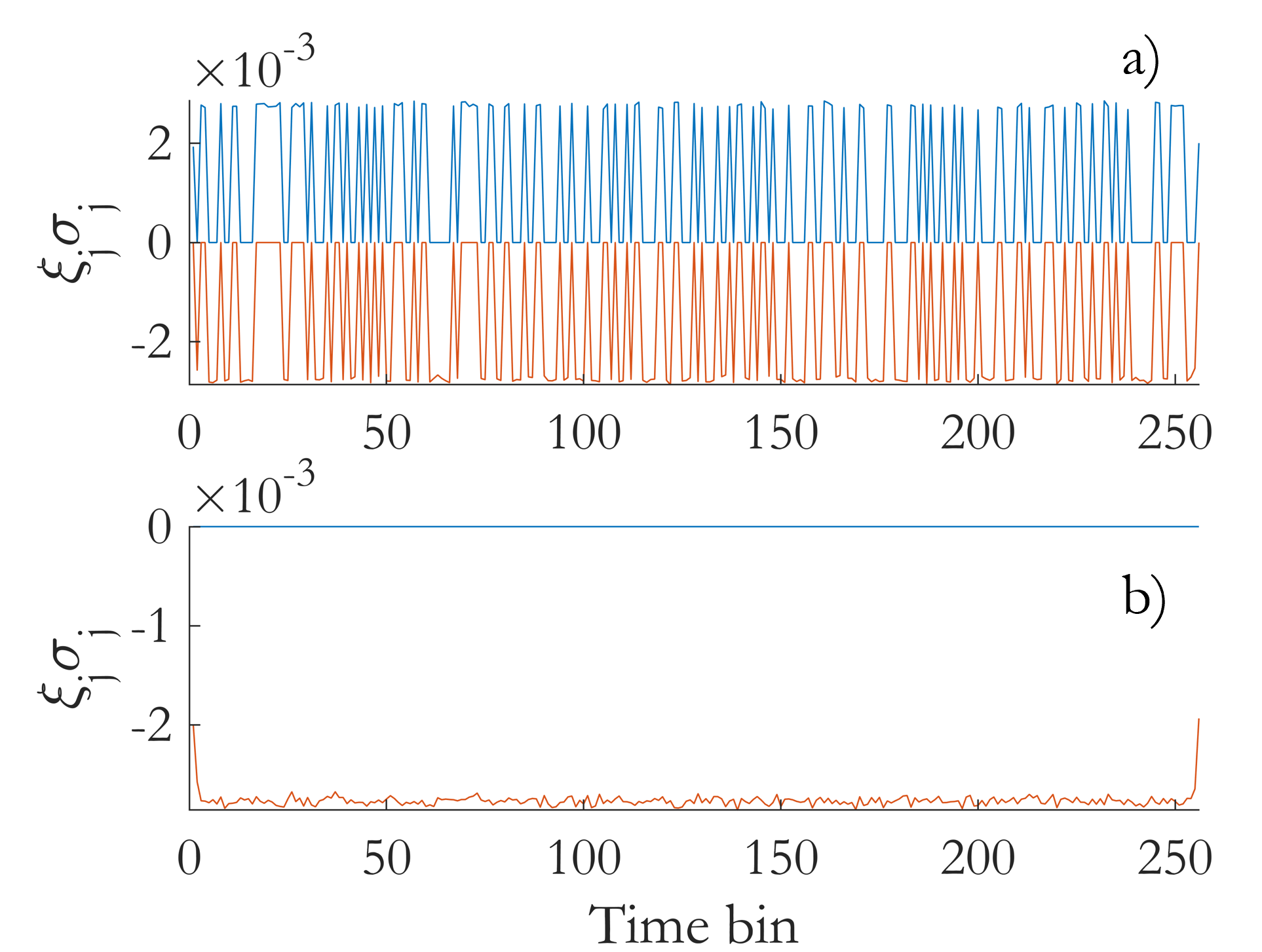}
\caption{Positive $\ket{\psi_1}$ (blue) and negative $\ket{\psi_2}$ (red) states (frames) of a quantum Mattis test with $d=256$ time bins at (a) test start, (b) test end.\label{SKquantum_InFrames}}
\end{figure}

Figure~\ref{figSKquantum_InPhArray} is the initial counts array  $P_H^{s}(i,j)$ after $N_f$=100 frame repetitions; it provides counts generated by time bin $j$ of output frame $C$ and $k$ of output frame $D$, as calculated from the terms in Eq.~\eqref{eq:QuantumH}. The equation can provide both positive or negative values.
Figure \ref{SKquantum_InFrames}a shows the time bin values $\xi_j\sigma_j$ for the generated states $\ket{\psi_1}$ with only positive values and $\ket{\psi_2}$ where only the negative are non-zero values. 

\begin{figure}[H]
\centering
\includegraphics[width=0.6\textwidth]{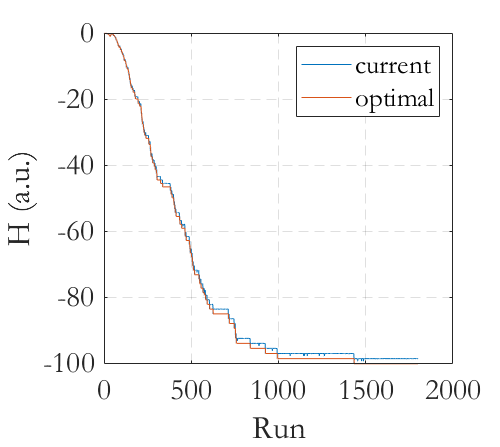}
\caption{Hamiltonian evolution of a quantum Mattis test with $d=256$ time bins.
\label{SKquantum_OutH}}
\end{figure}

The Hamiltonian evolution for repeated runs (with $N_f=100$ frame repetitions per run) is given in Fig. \ref{SKquantum_OutH}, showing convergence after 1500 runs. The corresponding final $\ket{\psi_1}, \ket{\psi_2}$ states are illustrated in Fig. \ref{SKquantum_InFrames}b. As expected, the final frames have constant or zero values. 

\section{Discussion and Conclusions}\label{sec12}

We have proposed a new kind of largely-scalable quantum annealear relying on room-temperature single-photon Ising machine, as well as a classical PIM based on time bins.
When operated in the classical regime, the coupling variables $\xi_j=\xi(t_j)\in[-b, b]$ and the spins $\sigma_j=\sigma(t_j)=\pm1$ are both implemented as complex amplitude modulation in time bin $t_j$, imposed by a single or two cascaded MZMs according to Eq.~\eqref{eq:Tmod}.
Simulation confirmed that a CW laser can be used at the input, greatly simplifying the setup at high time bin rates. The Mattis Hamiltonian of a 256-spin, using a CW laser with 10 MHz linewidth and modulators at $R=10$ Gbaud/s, converged to the ground state after 40000-60000 runs or $\approx 1.3$ ms. The MAC calculation rate $R_M$ for this machine is given by the frame rate ($R/d$) times $d^2$ MACs per frame, hence $R_M=dR$. A currently mature MZM technology allows modulation at baud rates $R=100$ Gbaud/s or higher; for a $d=10000$-spin problem, a MAC rate $R_M=1$ PHz is a possible target. In the same example, the rate related to the Hamiltonian measurement and spin flipping is $R/d=10$ MHz; hence, a $100$ ns frame period is generally much larger than the delay related to the processes of measurement, feedback propagation and spin flipping, which can be considered as negligible. 

The proposed technology with no hardware change is suitable for multiple or continuous values assigned to $\sigma_j$, thus implementing q-clock or $XY$ machines, conditioned to the resolution in measuring the center frequency spectrum.
The proposed hardware can also be adapted to simulate multidimensional spin vectors (hyperspins) \cite{Strinati:NatCom2022} in arbitrary dimension and metric, thereby opening the possibility to simulate quantum hyperspins \cite{Strinati_2025}. 
The output spectrum at carrier frequency $I(0)$, which provides the Mattis Hamiltonian, can be measured in the optical domain in several ways:

(i) By an optical spectrum analyzer (OSA), which provides the feedback of the Hamiltonian (the spectral at carrier frequency) to the FPGA. This method requires frames repetition, it is slow and expensive.

(ii) By an optical time lens \cite{Kauffman:10.1063/1.111177}, obtained using a dispersive element $D$  ($s^2$ ) followed by a phase modulator with synchronous phase $\exp(-it^2/2D)$, followed by a second dispersive element $D$. The device is capable of swapping the spectrum with the time signal, hence, a fast photodiode can read the spectrum in the time domain and find the central value (or the peak). The time lens provides a real-time power spectrum measurement, with no need of frame repetition, at a reasonable cost.

(iii) Using an optical grating to separate the spectrum components in space, and read the spectral center at carrier frequency using an aperture and fast photodiode. If the spectrum at the carrier frequency is properly resolved, the method provides real-time Hamiltonian at a low price.

(iv) Using a narrow bandpass filter, such as a Fabry-Perot, to isolate the spectrum at carrier frequency, and a synchronous fast photodiode to read the power. This method appears to be fast and cheaper.

(v) In the time domain, the spectrum $I(0)$ corresponds to the DC component (average value) after downconversion to baseband; an average value of the signal at the output of a photodiode, limited to a single frame, can in principle be used as an Hamiltonian estimate. 

At the quantum regime, the QPIM in Fig.~\ref{figSource_Quantum} provides the expected value of the Ising Hamiltonian by counting the output counts of time bin states; this makes the system a true high-speed, room-temperature quantum optimization computer processing a virtually indefinite number of qubits, defined as $\log_2 d$. Quantum processing speed is calculated as in the classical case, dividing by the number of frame repetitions per run, necessary to cumulate sufficient counts statistics. Hence, the maximum quantum MAC rate is given by $R_{Mq}=dR/M_f$; simulations have shown that a value $M_f=100$ is sufficient for Hamiltonian convergence, therefore a theoretical quantum rate of $R_{Mq}=10$ THz would be possible without considering sensors response time. This last aspect may represent the only restraint to the speed of a quantum TiPIM; required sensor speed is $R_s=R/d$=10 MHz in the example; commercial SNSPDs offer speeds of 40-100 MHz; hence, in the example the sensors dead time would not pose a limitation to the quantum speed.



\section{Funding}
We acknowledge support HORIZON-ERC-2023-ADG HYPERSPIM ‘Opto-
electronic and all-optical hyperspin machines for large-
scale computing’ no. 101139828. Views and opinions ex-
pressed are however those of the authors only and do not
necessarily reflect those of the EU or the ERC. Neither
the EU nor the granting authority can be held responsi-
ble for them.

\newpage

\section{Supplementary Material}

\begin{figure}[H]
\centering
\includegraphics[width=0.5\textwidth]{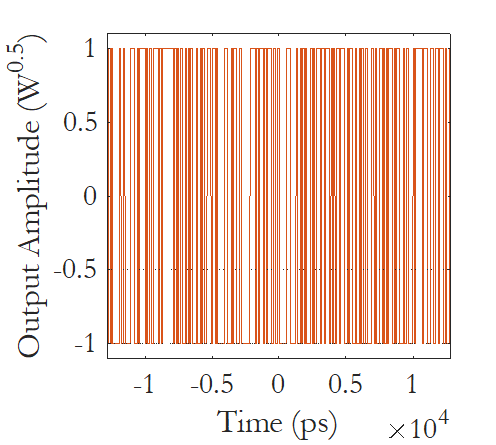}
\caption{Initial frame generated by the MZM.\label{figSKclassic_InFrame}}
\end{figure}   

\begin{figure}[H]
\centering
\includegraphics[width=0.5\textwidth]{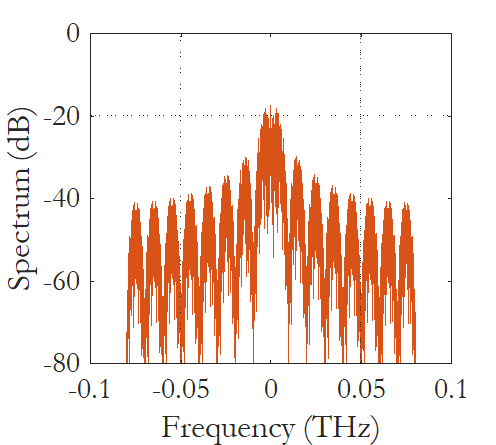}
\caption{Initial optical spectrum after the MZM.\label{figSKclassic_InSpectrum}}
\end{figure}   

\begin{figure}[H]
\centering
\includegraphics[width=0.5\textwidth]{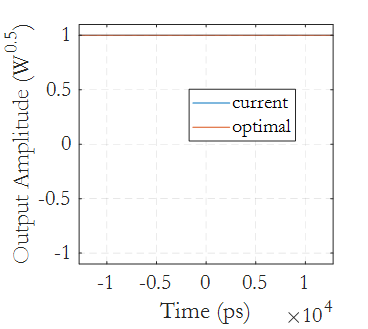}
\caption{Final frame generated by the classical Mattis test.\label{figSKclassic_OutFrame}}
\end{figure}   

\begin{figure}[H]
\centering
\includegraphics[width=0.5\textwidth]{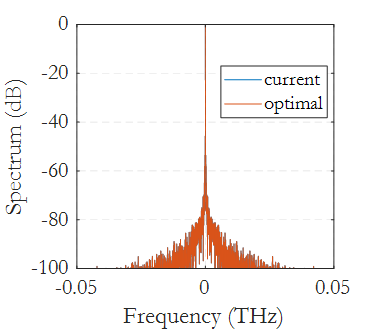}
\caption{Final optical spectrum generated by the classical Mattis test.\label{figSKclassic_OutSpectrum}}
\end{figure}   

\end{document}